\documentclass[11pt]{article}
\usepackage{geometry}
\usepackage{natbib}
\usepackage{url}
\usepackage{graphicx}
\usepackage{fancyhdr}
\usepackage{booktabs}
\usepackage[labelfont=bf]{caption}

\title{isoSeqQC: Improving Accuracy of Long Read Isoform Alignment}
\author{Anthony J. Greenberg$^1$, Brandon A. Turner$^2$, James E. Titus-McQuillan$^2$,\\ and Rebekah L. Rogers$^{2,3}$}

\date{}

\begin{document}

\maketitle
\noindent{1. Bayesic Research LLC, Ithaca, NY USA 14850  }\\
\noindent{2. Department of Bioinformatics and Genomics,  UNC Charlotte, Charlotte, NC USA 28223 }\\
\noindent{3. Department of Biological Sciences, The George Washington University, Washington, DC USA 20052}

\section*{Abstract}
Long read isoform sequencing promises to open doors to find new transcript structures with a complete account of exon usage. However, technical challenges in read alignment, transcript annotation, and data comparison currently obscure the complex relationships between emerging data and true genetic variability. To overcome these analytical challenges, we have developed new methods to correct read alignments and transcript annotations and tested them in non-model \textit{Drosophila}. Using change point statistics we flag poorly aligned read segments and realign them to produce more accurate read segment placement prior to downstream analysis. With corrected read segment alignments, we improve detection of intron/exon boundaries and identify chimeric transcripts. We find that small sequence re-arrangements, particularly when coupled with alternative splicing events, pose the greatest challenges to read alignments. Our work represents a technical step forward in isoSeq analysis, opening doors for studies of new exon formation and evolution of novel splicing patterns across species.

\section*{Introduction}
The advent of highly accurate long read sequencing promises key advances in modern genomics. Genome and transcriptome sequencing have unleashed potential for a catalog of genetic variation and high throughput assessment of the molecular impacts these mutations have in natural populations.  We now have the opportunity to survey transcript diversity in organisms then connect these to the mutational causes from SNPs, rearrangements, duplications, and deletions that vary across individuals.  Already with short read sequencing we have been able to identify mutations that alter transcript structures, create new exons, and form \textit{de novo} gene constructs \citep{Stewart2019,Rogers2010,Rogers2012}.  In the whole genome setting, we can identify shifts in transcript diversity and global patterns of exon usage \citep{Nanni2024,Titus2023,Glick2024}.  However, short reads limit our ability to identify full isoforms with precision even with copious data, especially when trying to discern how combinations of exons contribute to alternative transcript structures because cDNA from transcripts is sheared to produce small molecules, rendering fragments of isoforms rather than intact mRNAs \citep{Wang2009}.  These fragments must be assigned to transcripts in order to properly identify isoforms, a problem with innate computational complexity \citep{Trapnell2012,Trinity,ORP}.  Most often sequences are analyzed using \textit{de novo} assembly \citep{Trinity,ORP,Stringtie} or direct mapping to references \citep{Langmead2012,Trapnell2009,Trapnell2012}. Each of these approaches have encountered challenges for accuracy when using short reads. The sequence search space can be very complex when the number of potential exon-exon junctions escalates, when relationships across isoforms are non-transitive, and when ambiguity exists in the placement of intron gaps across sequences \citep{Litman2026,Robert2015}. Commonly, graphs have been required to represent the complexity of potential combinations present in the data \citep{Litman2026}. These computational challenges lead to even more mis-assignments when analyzing trans-spliced transcripts \citep{Kim2011}.  Moreover, repetitive sequence and low complexity regions complicate mapping of read sequences \citep{Robert2015} alongside this inherent problem of exon combinatorics.  With greater degrees of freedom during exon alignment, intron placement creates mathematical challenges in isoform read alignment even compared with analysis of genomic DNA.  If algorithms misplace sequences, misalignment or mis-assignment of exons to isoforms can introduce inaccuracies in genotyping that renders a false portrait of transcript structures as well as inappropriate inference of mutations \citep[i.e., SNPs, duplications, deletions, and rearrangements; ][]{Langmead2012}. 

Long read sequencing offers one promising solution to these transcriptome analysis and isoform identification problems \citep{Prjibelski2023}. Long reads can bridge across repetitive sequences most prone to misalignment, correctly identify chimeric constructs generated by duplication or rearrangement, and find trans-spliced exons that create new open reading frames across the genome. The end result is potentially fully accurate models of isoform diversity within populations, reflecting the ways that transcriptomes shift due to genetic variation. In theory highly accurate long read sequencing technology has progressed sufficiently to offer clear pathways forward for such accurate views of transcriptomes in both model and non-model species.  While we might wish for straightforward pipelines to analyze transcriptome data with long reads, at present, the boots-on-the ground reality remains challenging. Similar computational issues as those observed in past analyses with short reads remain even with high base pair accuracy in sequencing across full length transcripts.  Even sequences that should be perfectly matched are frustratingly still prone to misalignment. The gap introduction problem continues to complicate precise alignments in a whole genome setting and repetitive sequences or sample specific mutations drive mistakes in matching sequences to reference.  To positively identify all spliceoforms new approaches are necessary to correct alignment to fully connect exon-exon junctions and discern isoforms from full length single transcripts. If these technical challenges can be corrected then long reads offer massive potential to study exon usage patterns, modes of alternative splicing, transcriptome complexity, and genome annotation all with unprecedented precision.  

In pursuit of these goals we have developed a new statistical framework and bioinformatic pipeline to identify and correct inaccurate alignments in long read isoform sequencing data. Here, we present isoSeqQC, a bioinformatic pipeline to flag improper alignment and correct missing matches in isoSeq data. This software package is available with source code released under a BSD License, available for download at \url{https://github.com/tonymugen/isoSeqQC}. We use change point statistics \citep{lai95a} to flag mis-aligned segments of long reads, then trim and realign poorly aligned or unaligned read segments. Our software then generates new BAM files with corrected final data. Our pipeline further offers straightforward scripts for final QC against genome annotations.  The output offers improved alignments that can be used for isoform detection  and exon usage patterns with standard pipelines such as \texttt{Sqanti} \citep{SQANTI3}, \texttt{SQANTI-reads} \citep{SQANTIReads}, and \texttt{TranD} \citep{Nanni2024}. Code is portable across platforms and can be adapted to any aligner producing BAM formatted output files. We hope that this technical improvement offers meaningful gains in multiple fields of genetics, including studies for alternative splicing, isoform specificity, evolution of transcriptomes, and data driven genome annotation.  With this new solution to correct read misalignment, we can improve accuracy in isoform sequencing leading to more precise and powerful biological inference in transcriptome structure and isoform expression.

\section*{Materials and Methods}
\subsection*{Sample preparation and sequencing}
We cultured \textit{Drosophila yakuba} strains in temperature controlled incubators at 25$^\circ$C.  We collected virgin males and females within 1hr of emerging from pupae and aged for 2 to 5 days.  We dissected ovary and carcass for adult females and testes and carcass for adult males.  Samples were immediately flash frozen in liquid nitrogen and stored at -80$^\circ$C until shipping on dry ice. RNA extraction, library preparation, and PacBio sequencing were performed at the Mt. Sinai sequencing center. 

\subsection*{Read alignment}
Reads obtained from sequencing runs were stored in standard FASTQ files. The full alignment and quality control pipeline is detailed in the Supplementary File \verb|algn_pipeline.md|. To assess the impacts of genome assembly and annotation on isoform alignment, we used two reference genomes: the FlyBase v1.05 \citep{mainGnm07} and the GCF long-read \textit{de novo} assembly (downloaded from \url{https://www.ncbi.nlm.nih.gov/datasets/genome/GCF_016746365.2/}). We aligned the reads using the \texttt{minimap2} aligner \citep[version 2.30-r1287; ][]{li18a,li21a} with and without the help of annotation information, saving the alignments to BAM files using the default mapping quality cut-off 60. We analyzed each sample separately.

\subsection*{Alignment quality control and improvement}

We developed three command line tools to assess alignment quality, identify poorly mapped read portions, re-align these segments as separate reads and add them as secondary alignments to the initial BAM files. We use HTSLIB (version 1.22.1; the library underlying the popular \texttt{samtools} package, \citep{danacek21a}) to read and write BAM files, with the rest of the project implemented in C++17. The software is available at \url{https://github.com/tonymugen/isoSeqQC}. The library underlying the project is also available and its API is documented here: \url{https://www.bayesicresearch.org/softwareDocs/isoSeqQC/html/index.html}.

First, the \texttt{exoncoverage} program uses the BAM alignment and GFF annotation files that corresponds to the reference genome used to assess how many reads map to annotated genes. For a gene to be considered overlapping a read alignment its must be at least partially covered by a read that maps to the same strand. Per-read alignment summaries, including secondary alignment information, are output for all reads. Those that overlap a gene also get a summary of exon coverage from the primary alignment only and including all secondary maps. To estimate coverage, we enumerate all unique exons from all alternative transcripts for a gene and sort them by starting position (taking the strand into account). Exon position within each transcript is not saved to speed up evaluation and save on storage. The fraction of reference nucleotides that are covered by a match in the read is the coverage quality score per exon. Full output file documentation is available in the GitHub repository \texttt{README.md} file.

Second, the \texttt{partialmaps} command line interface (CLI) tool goes through the primary maps in a BAM file, identifies poorly aligned read portions, saves segment positions and optionally the corresponding sequences into a FASTQ file. To identify unmapped regions, we parse the primary alignment CIGAR string to identify read positions matching the reference. We then use a sliding window change point detection model to look for boundaries between well and poorly mapped portions if they exist. Sliding window methods have a long history in the change point detection literature \citep{lai95a} and are popular for their ease of implementation and robustness. We consider two windows of fixed length (set by the user) that flank a given reference position. We then estimate the Bayesian information criterion (BIC) difference between a model with a single match status for both windows and one with a change from match to mismatch or \textit{vice versa}. The likelihood portion of the BIC is the binomial with the number of trials equal to window size. Success count is the number of reference nucleotides that match the reference. The binomial probability parameter assuming a mismatched region is set to $p = 0.25$. The match probability can be set by the user. The biological interpretation of a match depends on the aligner software used. Most (including \texttt{minimap2} \citep{li18a,li21a}, the software we used here) consider a sequence matching if it is included in an aligned segment, even if there are nucleotide sequence differences between the read and the reference. However, this is not standardized and other aligners may flag sequence mismatches. The \texttt{partialmaps} tool also re-writes the primary alignment CIGAR string to replace the portions corresponding to the poorly aligned segments with \texttt{X} fields, retaining any insertion to the read elements (\texttt{I} in the CIGAR specification).

We next use \texttt{minimap2} again to align mismatched read portions. The final CLI tool we developed (\texttt{addremaps}) takes the resulting BAM files with successful remaps and adds these as secondary alignments to the original BAM files, replacing any previous secondary alignments and editing primary CIGAR strings to label the poorly matching regions as mismatches or soft clips if they are at read ends. Conceptually this approach is similar to past targeted realignment of low quality or error-prone mappings in genomic DNA alignment \citep{gatk}.

We wrote R scripts to summarize and plot the results from our exon coverage output. The code is available as a supplemental file (\verb|gene_model_plots.tar.gz|).

\section*{Results}

\begin{figure}[htp]
	\begin{center}
		\includegraphics[width=0.9\textwidth]{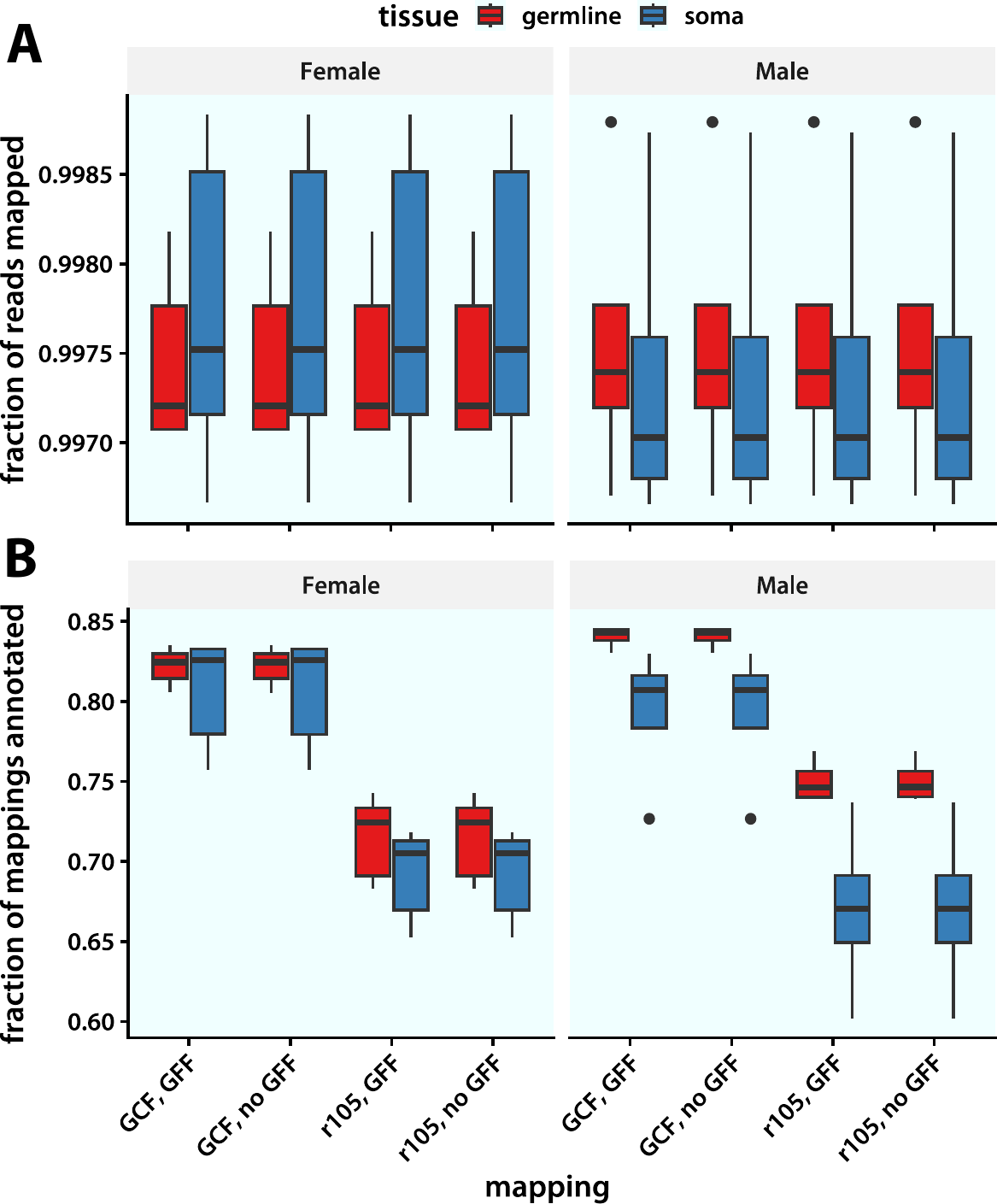}
		\caption{\textbf{Initial read mapping rates.} (\textbf{A}) Overall read mapping rate. (\textbf{B}) Fraction of mapped reads overlapping annotated genes.}
		\label{fig::mappingRates}
	\end{center}
\end{figure}

We generated between 140,000 and 926,000 long reads per sample using the isoSeq platform for five \textit{D. yakuba} lines in the soma and germline of both sexes. New highly contiguous reference genomes are now available for non-model \textit{Drosophila}. They come with \textit{de novo} annotations separate from the original efforts \citep{mainGnm07}. To assess the impacts of genome assembly and annotation on isoform alignment, we used \texttt{minimap2} \citep[version 2.30-r1287; ][]{li18a,li21a} to align our long RNA reads to two reference genomes (GCF; \url{https://www.ncbi.nlm.nih.gov/datasets/genome/GCF_016746365.2/}, and FlyBase \citep{mainGnm07}). The aligner offers an option to use exon boundary information from annotation data. We ran our alignments with and without this option to assess its effect on mapping quality. Alignment rates exceeded 99\% in all cases (Figure \ref{fig::mappingRates}A). While slightly fewer reads from male somatic samples were successfully mapped, neither reference kind nor annotation use affect alignment rates.

Each reference genome comes with its own annotation. Both identify around 16,000 genes. FlyBase genes are 200 base pairs shorter on average (1850bp; 95\% confidence interval: [80, 39350]) than GCF annotations (2050bp; 95\% CI:  [120, 41500]). While more than 80\% of the reads mapped to the GCF reference overlap a gene (our definition of an overlap requires the read to be on the same strand as the candidate gene), only between 70 and 75\% of the reads mapped to the FlyBase genome intersect a gene (Figure \ref{fig::mappingRates}B). Gene overlap rates are somewhat lower in samples from the male soma regardless of the reference. The use of annotation information during alignment does not affect the overlap fraction. However, using annotation information does improve the overlap with exons in around 1\% of reads that cover at least one exon of a gene (Supplemental Figure \ref{sfig::gffUseEffect}). Match rate enhancement is stronger for alignments to the FlyBase reference. GFF file use does very occasionally make the exon coverage worse, but this is dwarfed by improvements.

\subsection*{Remapping particularly affects multi-exon genes}
 To identify sections of mapped reads that are poorly aligned, we implemented a sliding window based change-point detection model (see Methods for details). The change points are between aligned and unaligned regions. This method is computationally efficient and easy to implement, but has the limitation that unaligned regions shorter than window size cannot be identified if they are at the ends of reads.  We saved unaligned read portions as separate sequences and again used \texttt{minimap2} to re-map them to the same reference genomes as the original mapping. Successful (with mapping quality exceeding 60 and more than 95\% identity of the read segment with the reference) re-alignments were added as secondary records to the original BAM files (replacing any existing secondary alignments). We then ran our quality control software (\texttt{exoncoverage}, see Methods for a detailed description) to see where these portions are re-mapped relative to the original full read.

If a read overlaps an annotated gene on the same strand, the output of \texttt{exoncoverage} includes information on the fraction of nucleotides in each exon that match the read. Note that the interpretation of a match can vary depending on the alignment software used. For example, \texttt{minimap2} flags the whole aligned region as a match even if there are nucleotide differences between the read and the reference. However, there is no guarantee that other software will do the same.

Our \texttt{exoncoverage} tool reports matches separately for the primary alignment and the best match including all secondary maps. In our case these are the re-maps from the additional \texttt{minimap2} runs using poorly aligned read portions. Exons are sorted first by their start position and, if that is the same for alternative exons, by the end. Thus, individual transcript information is lost in the interest of processing and presentation efficiency. We used the best exon coverage statistics to classify reads into those that are un-annotated (not overlapping any gene), poorly annotated (overlapping a gene, but no exon with more than 90\% coverage), or overlapping a single- or multi-exon gene. The contrast between single- and multi-exon genes is important because if we are concerned that intron-induced alignment gaps drive mapping mistakes, single-exon genes that do not have this problem can serve as controls.

\begin{figure}[htp]
	\begin{center}
		\includegraphics[height=0.85\textheight]{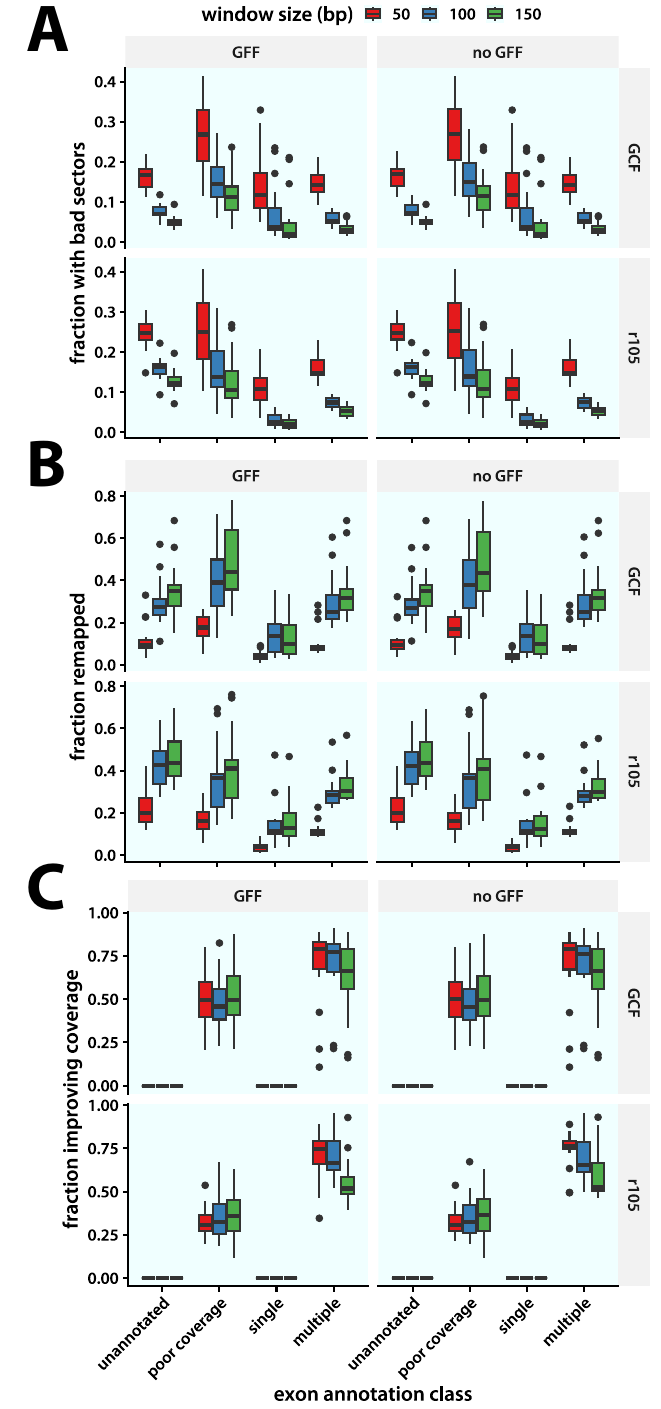}
		\caption{\textbf{Read segment re-mapping statistics.} (\textbf{A}) Fraction of mapped reads with unaligned segments. (\textbf{B}) Fraction of reads with successful re-maps that realign at the same locus. (\textbf{C}) Fraction of local re-alignments that improve at least one exon coverage.}
		\label{fig::remapRates}
	\end{center}
\end{figure}

Overall, about a third of all reads contain poorly mapped sections (Figure \ref{fig::remapRates}A). Adding annotations to \texttt{minimap2} runs does not appear to have any effect on overall mis-alignment rates, and neither does the reference used. While reads that overlap genes but do not cover any exons well have a slightly elevated rates of poor mapping, window size used in mis-alignment identification has the largest effect. In particular, 50 base pair (bp) windows find more unmapped read regions. This is expected because window size sets a threshold on the length of edge mis-alignments that is possible to find, as mentioned above. 

There is much more heterogeneity in the rate of successful alignment gap re-mapping (Figure \ref{fig::remapRates}B). A significantly smaller fraction of poorly mapped regions identified using 50 bp sliding windows is re-aligned. There is not a big difference between 75 and 100 bp windows. About 40\% of the mis-alignments identified using these larger windows in reads that overlap genes but do not cover any exon well (suggesting a mis-annotation) are successfully re-aligned to either genome. Re-alignment rates are slightly lower for reads covering multi-exon genes, but are less than a quarter for single-exon loci (Figure \ref{fig::remapRates}B). About half of successful re-maps of the poorly covered and multi-exon genes in the FlyBase reference occur far from the original locus, suggesting that the mis-alignment is not simply due to gaps introduced by introns. In contrast, most re-maps of GCF-aligned read portions are within the original gene (Supplemental Figure \ref{sfig::remapFractions}A, B). The vast majority of reads have only one successfully re-aligned segment per read across all classes (Supplemental Figure \ref{sfig::improvePerRead}).

Around three quarters of the re-mapped reads covering multi-exon genes improve coverage of at least one exon (Figure \ref{fig::remapRates}C). This rate falls to zero in single-exon genes, suggesting that intron-driven gap mis-alignment may affect isoSeq read mapping. Mapping to poorly annotated genes is also improved, particularly in the GCF reference. There are also more exons affected by the re-mapping for these genes (Supplemental Figure \ref{sfig::improvedExonPositions}A). There does not appear to be bias towards the 5' end of the identity of the improved exons (Supplemental Figure \ref{sfig::improvedExonPositions}B) even though reads are initialized at 3' ends and thus premature extension termination may have affected mapping quality.

\subsection*{Small re-arrangements complicate alignments}
\begin{figure}[htp]
	\begin{center}
		\includegraphics[width=0.9\textwidth]{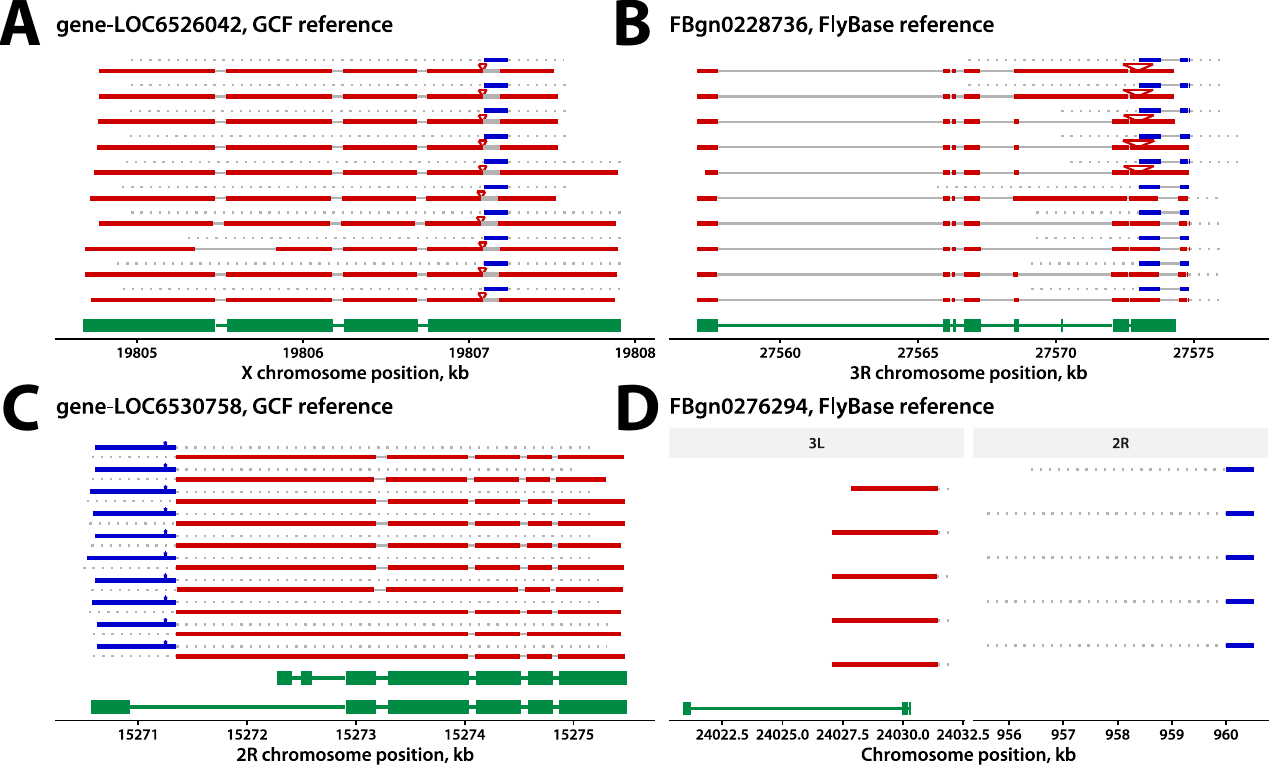}
		\caption{\textbf{Example gene models with mapped reads.} Annotated transcripts are in green, primary read alignments are in red (with gray segments marking unmapped segments), and re-maps are in blue. Introns are depicted using thin lines. (\textbf{A}) A gene with a tandem duplication in the reads that is absent in the reference. (\textbf{B}) A gene with a local re-map that overlaps the primary alignment due to an interaction of a tandem duplication plus insertion with alternative splicing. (\textbf{C}) A gene with a local re-alignment with a limited overlap due to a small tandem duplication. (\textbf{D}) A gene with an unlinked re-alignment indicating trans splicing or a rearrangement product.}
	\label{fig::geneModels}
	\end{center}
\end{figure}

Optimizing alignment parameters in a whole genome setting is likely to be complex, and even well tuned software made for transcript alignment cannot correctly place all read segments within the genome.  Curiously, we identify multiple cases where local realignment of poor alignments can correctly place read segments with high fidelity sequence matches in regions that overlap the original placement (Figure \ref{fig::geneModels}A). Such cases raised questions regarding the genetic and bioinformatic causes of misalignment.  Here, isoSeqQC identifies a segment internal to an exon with poor alignment quality from X:19807140-19807239 with an insertion in the read.  Based on the original alignment, we might infer highly divergent sequence. However on realignment, we place the segment with high quality matches (ten reads with 100\% sequence identity and a single read with one nucleotide mismatch) but with a 48bp tandem duplication that overlaps the original high quality read alignment. Thus, in this case while \texttt{minimap2} can only flag an aberration in alignment, isoSeqQC can further clarify that it is a tandem duplication. This interpretation of the pattern in Figure \ref{fig::geneModels}B is supported by an independent re-alignment of read sequences using \texttt{Clustal Omega} (Supplemental File \verb|gene-LOC6526402_subset_clustal_manual.clu|) \citep{sievers18a}.

The FBgn0228736 locus is a particularly interesting example of this behavior where first pass alignment fails to identify accurate transcript structures due to a combination of a duplication and alternative splicing. The duplication is not present in the reference and appears to be confined to one of the isofemale lines (Cascade 19 16) we sequenced. There are at least four alternatively spliced transcripts produced from this gene (Figure \ref{fig::geneModels}B). We present ten representative examples, but each configuration is supported by at least two reads in our data, coming from female soma and ovary samples. Regardless of the splicing patterns elsewhere in the transcript, when the 3'-most intron (located in the duplication starting at the 27574807 position on the chromosome 3R) is not spliced out (the top five reads in Figure \ref{fig::geneModels}B), the aligner flags the 5' copy of the duplication as an insertion and aligns the 3' copy to the reference. This is presumably because the copy with the un-spliced intron provides a higher alignment score. However, when both introns are spliced out (bottom five reads in Figure \ref{fig::geneModels}B), the 3' copy of the duplication is left as a soft clip. In both cases, our procedure properly re-aligns the problematic segment. We confirmed this interpretation by re-aligning these read segments using \texttt{Clustal Omega} (Supplemental File \verb|FBgn0228736_subset_clustal_manual.clu|).

Small duplication can also completely disrupt an alignment, as seen at the 5' end of the gene-LOC6530758 gene (Figure \ref{fig::geneModels}C). A local re-arrangement at this locus induces the aligner to flag the rest of the read as unaligned (recorded as a soft clip CIGAR field). Our approach allows us to add a re-alignment that clarifies the underlying genomic change.

\subsection*{Chimeric Constructs Corrected Through Realignment}

While the gap \textit{vs} mismatch question clearly affects introns, the computational complexity of alignment is even higher for trans spliced or chimeric transcripts induced by complex mutations \citep{Kim2011}.  Gap placement with local alignment extension requires a reduced search space compared with whole genome searches for alternative placement, and we have found that aligners struggle in both genomic DNA searches \citep{Turner2026Yak} and the current isoSeq data. Using isoSeqQC, we identify low quality and severely clipped reads, frequently placing these sequences in alternative locations with high quality. One example can be seen on chromosomes 3L and 2R where a chimeric transcript is produced by a genome rearrangement (Figure \ref{fig::geneModels}D). With the second pass alignment we observe a high quality alignment for the unplaced read segment on chromosome 2R between 960008 and 960525 bp, obscuring new exon formation.  In short read data such a construct might appear as a very short $\sim$500 bp \textit{de novo} gene without a clear mutational cause, but with full transcript models in these higher quality isoSeq alignments, we can connect the transcript segments to correctly identify chimeras.  Without second pass alignment, the full impact of rearrangement on the transcriptome would be missed, and cases of new transcript formation will be masked even in this high quality long read data. The improved alignment quality produced by our pipeline lets us achieve greater precision and reveal the true isoforms produced by these mutations.  For studies of genetic novelty, these approaches will be all the more essential to identify novel chimeric transcripts produced by new exon combinations.

\section*{Discussion}

In this study we have \textit{Drosophila yakuba} data to demonstrate that poor alignment quality for highly accurate long read isoform sequencing complicates identification of transcript structures. While most reads are accurately matched to the reference, regions of low quality alignment can offer false representation of transcript structure, exon usage, and read placement. While these events are not frequent enough to affect most genome-wide alignment summary statistics, identification of genetic and transcript novelty requires correct interpretation of precisely such events. Collectively, our results suggest that inference of isoform structure requires improvements in alignment accuracy and completeness.  As a tool for greater rigor and precision, isoSeqQC is likely to offer useful solutions for the field as a whole but especially in studies of genetic novelty and structural variation. 

\subsection*{Software Release and Best Practices}
To improve the usefulness of long-read mRNA sequencing for novel transcript identification and genome annotation, we developed a set of open source command line tools. They identify poorly aligned read segments, prepare them for re-alignment, add successfully re-mapped segments as secondary records, and summarize the quality of these re-alignments and their relationships to annotated genes. The software only depends on the HTSLIB library \citep{danacek21a} and is freely available at \url{https://github.com/tonymugen/isoSeqQC}. Full source code is available for users to develop or modify when necessary.  While we used \texttt{minimap2} in this study, other aligners can also be used as long as their output can be converted to the BAM format. Software is built to be modular as well as portable so that components can be used individually as alignment methods progress and adapted readily for separate applications. For example, one only use the \texttt{partialmaps} tool to find poorly aligned read segments and feed the results to tools of one's choosing. In addition, we offer R scripts for visualization of read mapping alongside gene annotations.  Users requiring single gene analysis are likely to find these post-alignments scripts useful in single gene or candidate studies of alternative splicing. Alternatively, BAM files can be readily imported into genome software like \texttt{igv} or \texttt{Galaxy} for downstream analysis. We hope that these new tools will improve analysis across the field for any user using long read isoform sequencing data in whole genome or targeted settings.
  
\subsection*{Inference of Transcript Structure Depends on Alignment Quality}
We have observed multiple instances where long reads are misplaced but can be matched with high accuracy after trimming and secondary realignment. We are able to correct dropped alignments that manifest as soft-clipping as well as spurious alignment with high levels of mismatch. Misalignment  renders false reports of exon number, exon length, exon placement, and exon combinations into isoforms.  In these situations, downstream inference will be compromised without correction whether or not whole genome QC metrics at gene level shift significantly, correct identification of isoform structures requires new tools like isoSeqQC to correct. With correct read placement we can improve inference of isoform structures, exon usage patterns, retained introns, and exon-exon boundaries. With copious data production, these tools are now all the more necessary to correctly account for splicing patterns in biological data sets. 

Short reads led to major advances in analysis of gene expression over microarrays.  Long reads offer even greater information regarding splicing patterns and transcript structures. In gene annotation, long reads matched to reference genome can inform transcript models to offer catalog gene content with greater support from empirical data.  With long reads sequenced from different tissues, time points, and sexes within a species we can determine alternative splicing patterns that underlie biological differences in gene regulation, including in clinical samples. Moreover once gene expression and splicing patterns are established within species, we can begin to pursue cross-species comparisons that reveal evolutionary divergence in gene expression and transcript usage \citep{Bankole2026}. These issues are likely to be all the more essential as researcher approach transcriptome analysis in  non-model species where less past data is known to validate gene models and offer external quality checks. Our work to develop greater accuracy in alignment will help these research tracks succeed in producing meaningful biological insights from this new source of long read data. As the field moves forward continued attention to precision in alignments will be essential to ensure sound inference from the technological advances that long read sequencing can offer. 

\subsection*{Indels Complicate Alignment in \textit{Drosophila}}
We have found multiple cases where insertion, deletion, or small duplication is sufficient to throw read alignment with \texttt{minimap2} out of frame. Rather than placing a gap and re-initiating alignments with a short overlap or gap, the aligner continues to place read segments with mismatches or insertions, sometimes eventually introducing enough gaps to push later read segments back into the correct alignment frame, or giving up and flagging an end portion of a read as unaligned. Despite their compactness, \textit{Drosophila} genomes are known to harbor numerous indels or short duplications \citep{Petrov1998,Massouras2012,Cardoso2012}, with higher rates of modifications appearing in late replicating genomic regions \citep{Cardoso2011}.  Correcting bioinformatic pipelines for the effects of these mutations will be essential for proper alignment quality in \textit{Drosophila}. While it is unclear at present whether and how these effects may alter alignment in genomic data for other taxa, including humans, it seems reasonable to assume that the issues we uncovered so far will continue to be important, since deletions, duplications, and alternative splicing are wide-spread across the tree of life. We will continue the development of these tools to take into account any new patterns that may complicate re-alignment. Future work will likely reveal whether genomes require special treatment. 

Similar issues have arisen in cross-species comparisons of transcript models during inference of evolutionary mechanisms and outcomes of isoform change where divergent segments can create the false impression of exon splitting or fusion when alignments do not account for indel-driven differentiation \citep{Bankole2026}. The problem of alignment in the face of multi-basepair changes is likely to be general across applications, and badly needs solutions. While isoSeqQC was developed for the problem of isoSeq alignment, quality control pipelines with change-point statistics should be generalizable across any application that offers BAM output format. Application of these tools can offer a means to develop masking files for poor alignments and may be readily adapted for genomic DNA realignment. As such we hope these tools offer multiple use cases that will improve analytical outcomes across the field of long read genomics. 

\subsection*{Chimeric Constructs Require Split Alignments}
Chimeric transcripts are formed when duplications or rearrangements combine segments to shuffle exons together, creating new open reading frames. In addition, combinations of 5' ends of genes with previously untranscribed regions can generate new exons, mimicking effects of \textit{de novo} gene creation \citep{Rogers2017}. To correctly identify these alternative genetic constructs, accurate read alignment is required to correctly place segments in their respective genomic regions.  Without split read alignment, portions of genes may be lost, obscuring true genetic structures. Hence, simplistic approaches to mask low quality alignments without attempting proper placement will miss this critical source of genetic variation.  As key contributors to evolutionary innovation, these alternative genetic constructs deserve proper attention and correct analysis. For studies of genetic novelty and the functional impacts of complex mutations, it is imperative to implement solutions like isoSeqQC so we can reveal the true genetic variation that is present in the data.  With more accurate alignment methods we can offer a more complete account of transcriptome structure and complexity across natural populations. 

\section*{AI use disclosure}

No large language models (LLMs) were used in text preparation, data analysis summaries, or graphical presentation of results. The algorithms described and their implementation are also human-generated. We used Claude Code Opus 5.5 to analyze the project for bugs and vulnerabilities, and to improve unit test coverage. Several problems were found and fixed with the help from Claude Code. The authors stand by the analysis results and all software generated. 

\section*{Acknowledgments}

This work was funded by NIH NIGMS R35 GM133376 to RLR.  Sequencing was performed at the Mt Sinai Sequencing Core.

\clearpage

\clearpage

\clearpage

\setcounter{figure}{0}
\renewcommand{\figurename}{Supplemental Figure}

\begin{figure}[htp]
	\begin{center}
		\raisebox{3in}{\textbf{A}}\includegraphics[width=0.46\textwidth]{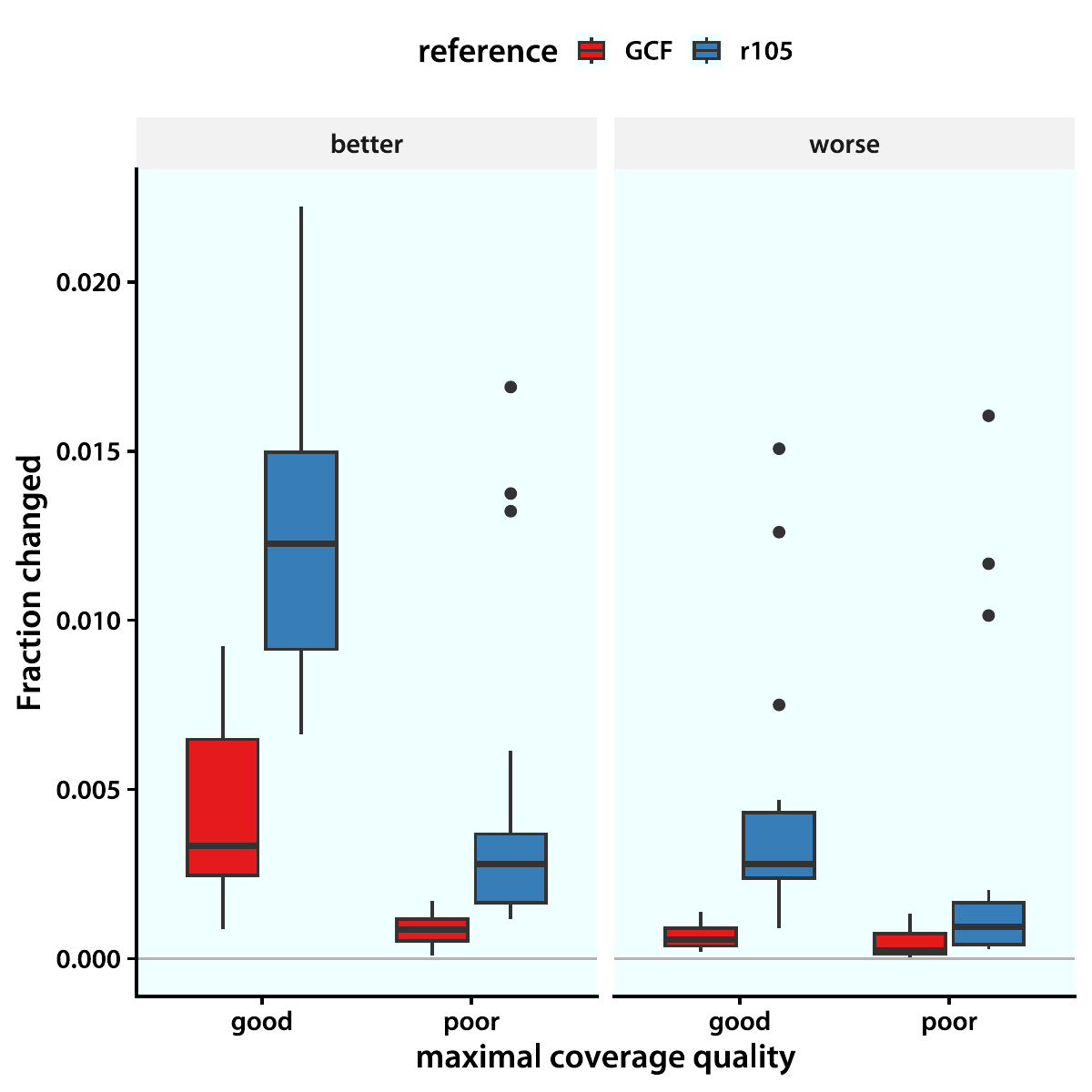}\hspace{\stretch{1}}
		\raisebox{3in}{\textbf{B}}\includegraphics[width=0.46\textwidth]{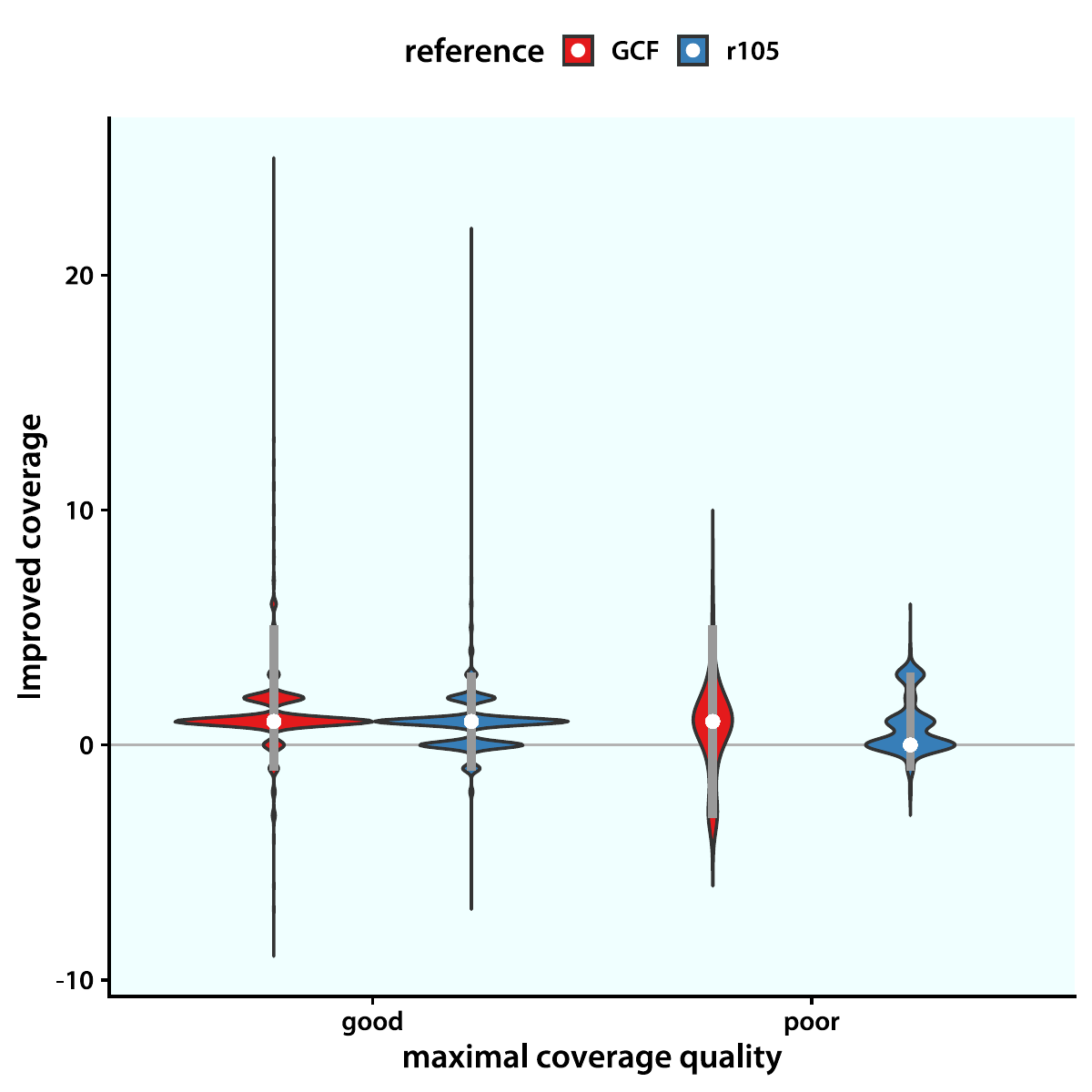}
		\caption{\textbf{Exon coverage change due to GFF use in alignment.} Exon coverage was measured as the fraction of reference nucleotides in an exon that have a match in a read. If at least one exon in an annotated gene has coverage above 0.9, this gene is considered well covered (``good'' in the plot x-axes). Otherwise, it is marked as ``poor.'' We compared coverage for the same genes with and without GFF use in \texttt{minimap2} alignment. (\textbf{A}) Fraction of annotated genes with improved and worsened read coverage. (\textbf{B}) Counts of improved (by more than $10^{-4}$) exons, subtracting the number with worse coverage.}
		\label{sfig::gffUseEffect}
	\end{center}
\end{figure}

\begin{figure}[htp]
	\begin{center}
		\raisebox{3in}{\textbf{A}}\includegraphics[width=0.46\textwidth]{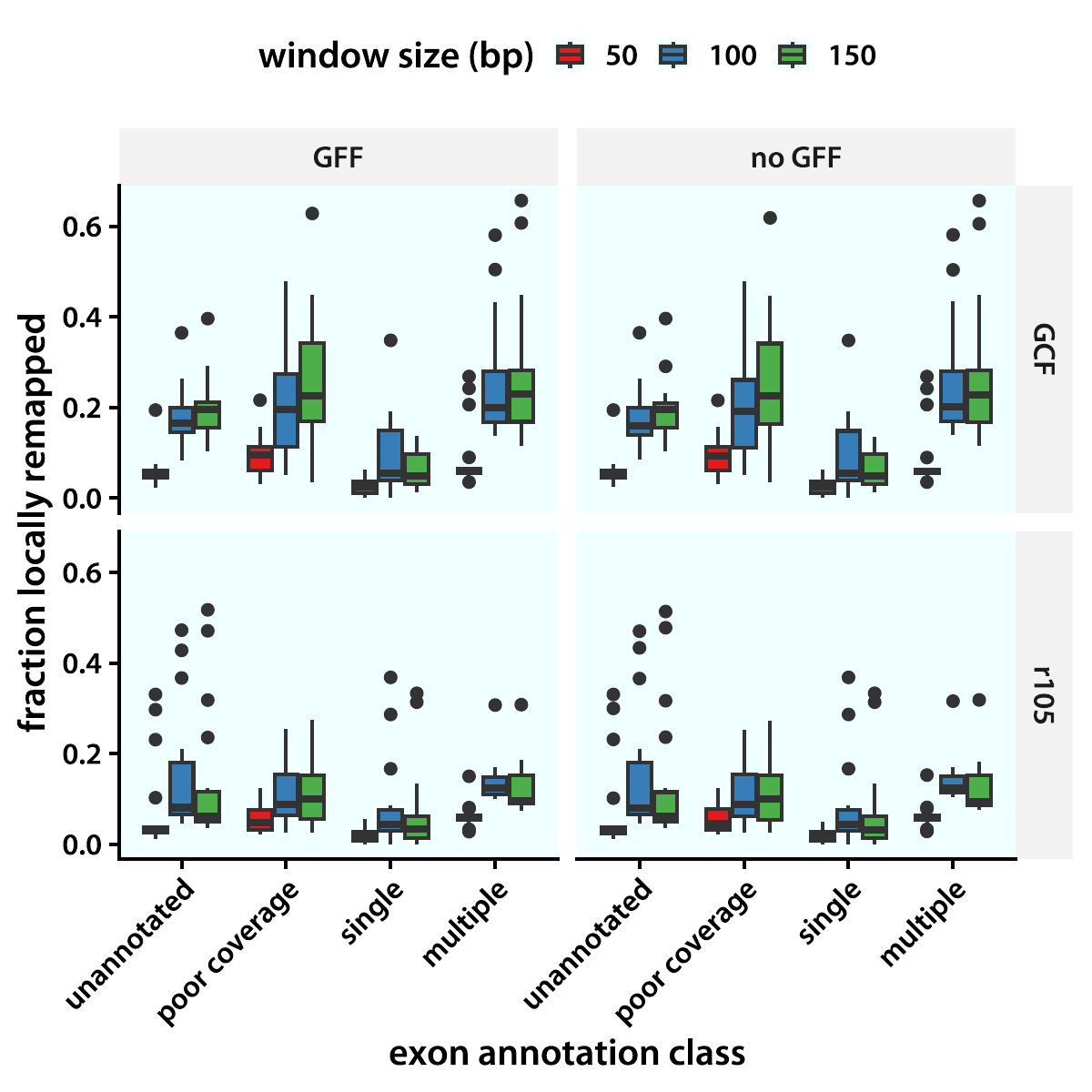}\hspace{\stretch{1}}
		\raisebox{3in}{\textbf{B}}\includegraphics[width=0.46\textwidth]{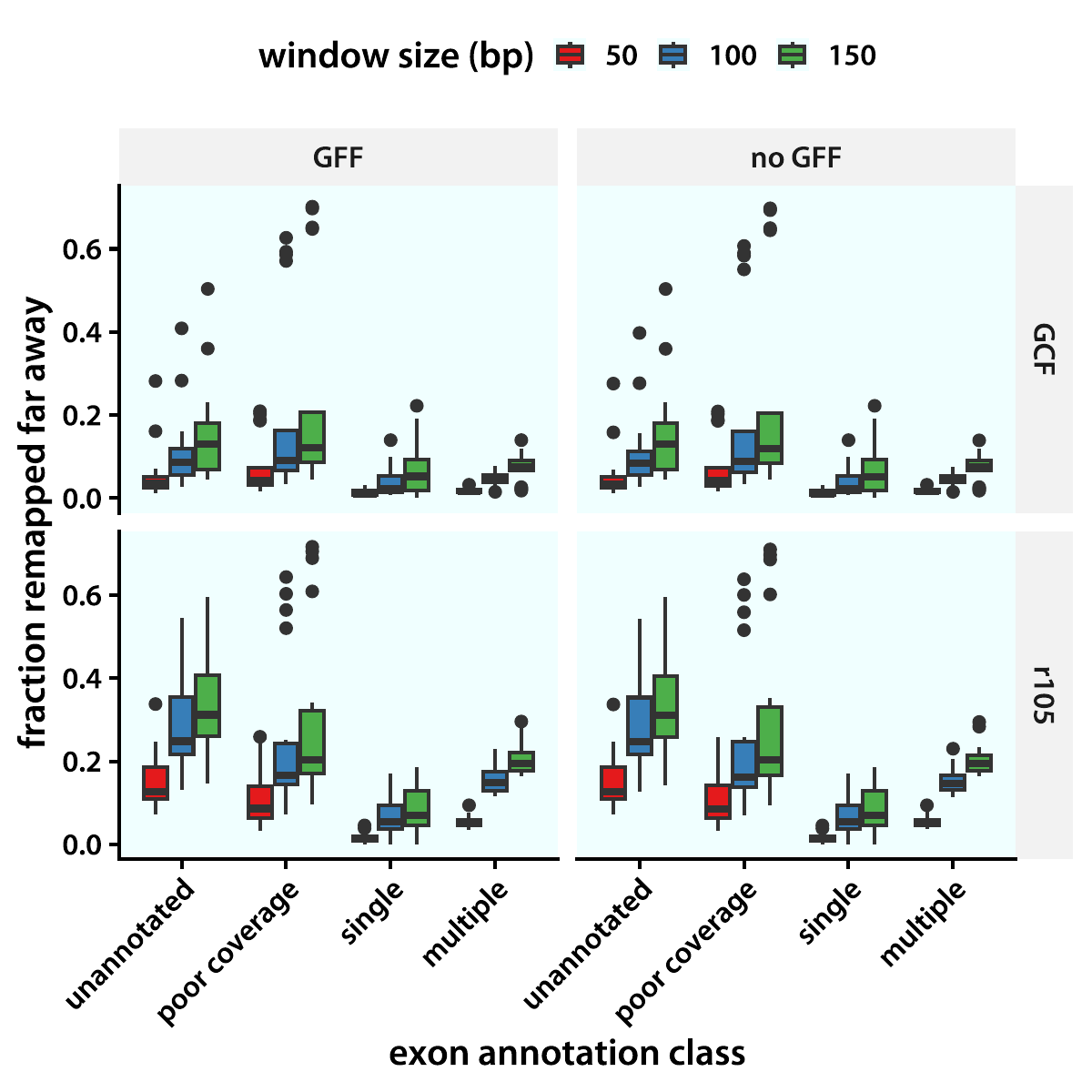}
		\caption{\textbf{Remap location distributions.} (\textbf{A}) Fraction of remapped read segments falling within the primary gene. (\textbf{B}) Fraction of read segments re-mapping elsewhere in the genome.}
		\label{sfig::remapFractions}
	\end{center}
\end{figure}

\begin{figure}[htp]
	\begin{center}
		\includegraphics[width=0.95\textwidth]{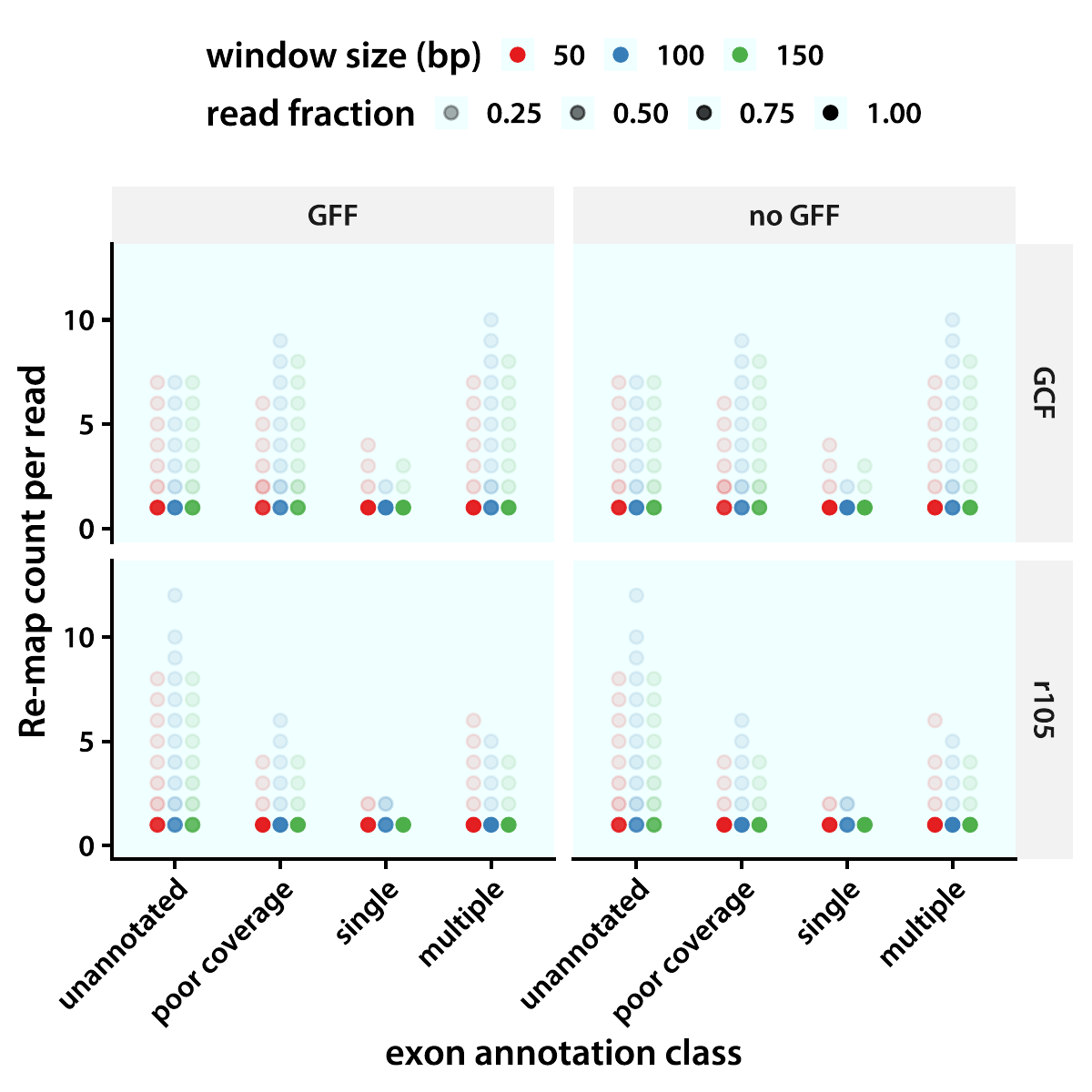}
		\caption{\textbf{Re-map count per read.} Point transparency reflects the fraction of all reads in the respective re-map count category.}
		\label{sfig::improvePerRead}
	\end{center}
\end{figure}

\begin{figure}[htp]
	\begin{center}
		\raisebox{3in}{\textbf{A}}\includegraphics[width=0.46\textwidth]{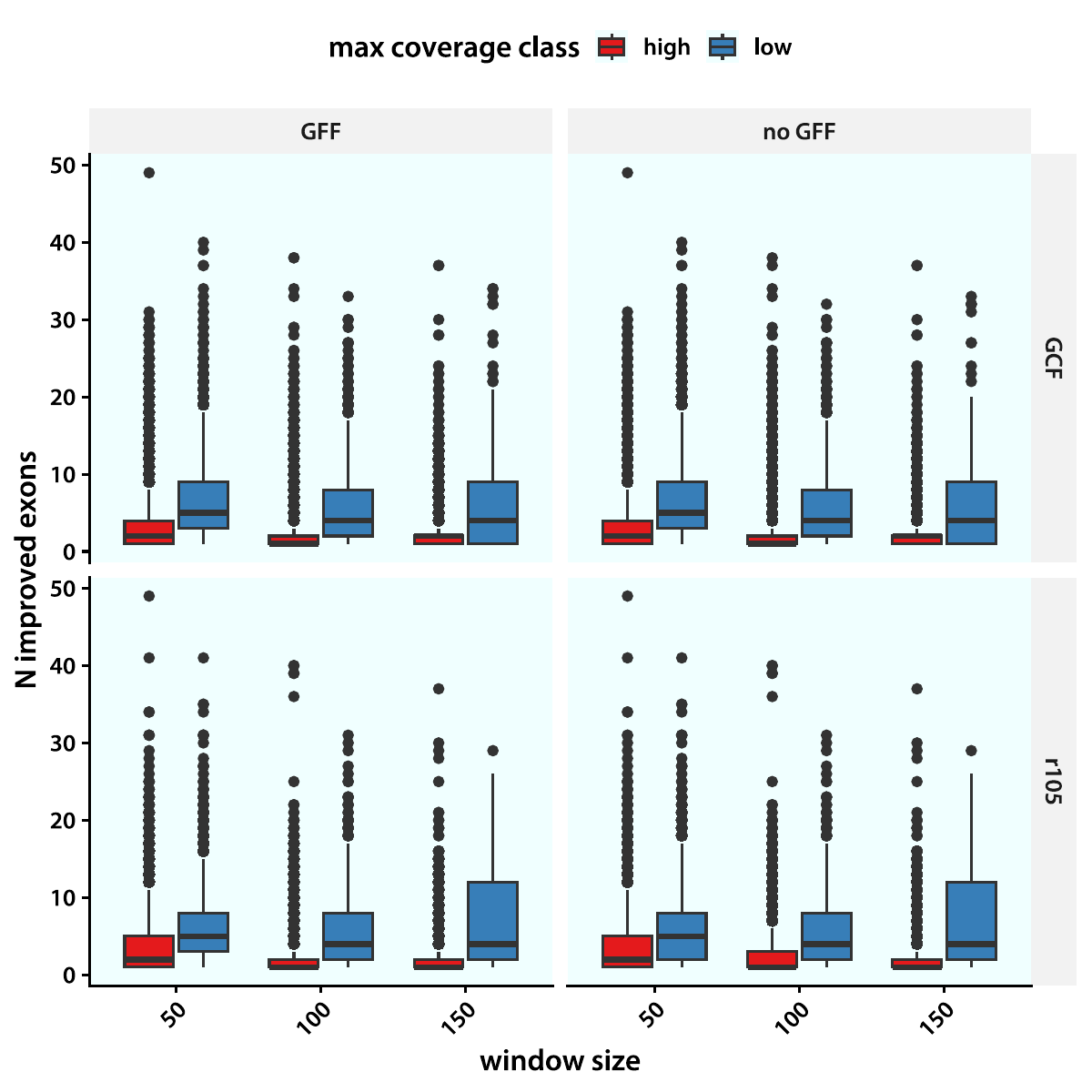}\hspace{\stretch{1}}
		\raisebox{3in}{\textbf{B}}\includegraphics[width=0.46\textwidth]{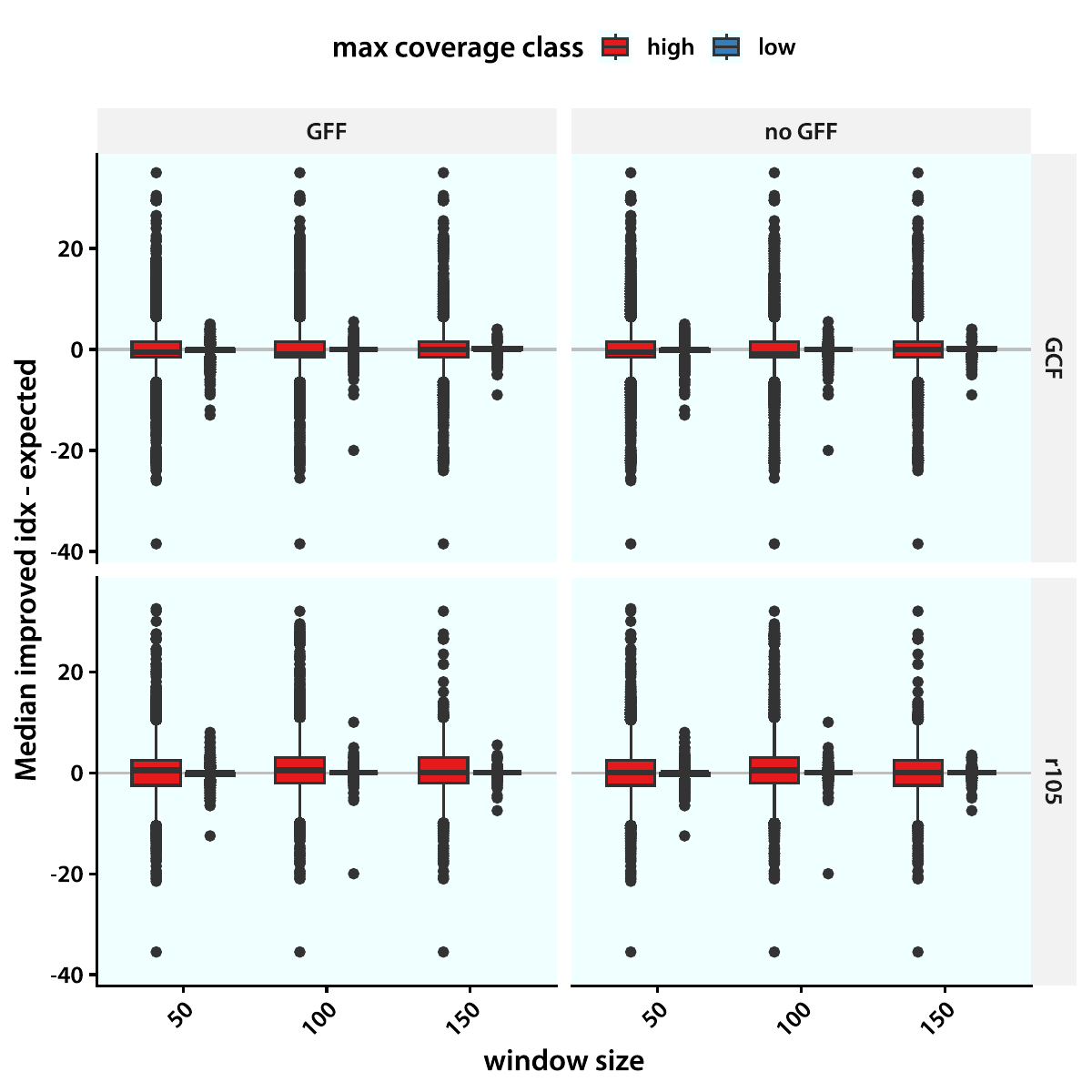}
		\caption{\textbf{Distribution of exons improved by re-maps in multi-exon genes.} (\textbf{A}) Number of exons improved by a re-alignment. (\textbf{B}) The median difference between the improved and expected exon indexes. The index is the position of the exon in the gene, with the first exon having index 1. The expected value is the median index of all exons covered by a read. High-coverage genes have at least one exon with more than 90\% of the nucleotides identical to a read, while low-coverage genes have none.}
		\label{sfig::improvedExonPositions}
	\end{center}
\end{figure}

\clearpage

\bibliographystyle{genetics}
\bibliography{bibliography.bib}
\end{document}